\documentclass[aps,prl,twocolumn,superscriptaddress,nofootinbib]{revtex4-2}
\usepackage{graphicx}
\usepackage{amsmath,amssymb}
\usepackage{longtable}
\usepackage{xcolor}
\usepackage[colorlinks=true,linkcolor=blue,citecolor=blue,urlcolor=blue]{hyperref}

\newcommand{\Lnu}{L_\nu}
\newcommand{\Emax}{E_p^{\max}}

\begin{document}
\rightline{FERMILAB-PUB-26-0846-T}
\title{Cosmic Distances from Neutrino Spectra}

\author{Gonzalo Herrera}
\affiliation{Department of Physics and Kavli Institute for Astrophysics and Space Research, Massachusetts Institute of Technology, Cambridge, MA 02139, USA}
\affiliation{Department of Physics and Laboratory for Particle Physics and Cosmology, Harvard University, Cambridge, MA 02138, USA}


\begin{abstract}
The cosmic distance ladder has so far been built almost entirely with photons. Here we show that high-energy neutrinos can measure cosmic distances with their own spectra. In the coronae of accreting supermassive black holes, the maximum proton energy sets both the neutrino luminosity and the spectral index seen by neutrino telescopes, so that brighter sources appear harder, much as brighter type Ia supernovae fade more slowly. The spectrum fixes where the proton cutoff lies but not how much power is injected below it, but in coronal models that normalization is expected to follow the black hole mass. Calibrated on nearby sources with redshift-independent distances, the relation would turn neutrino telescopes into a distance ladder able to measure the Hubble constant below 10$\%$ precision and to test the opacity of the Universe to high-energy neutrinos. The two currently brightest Seyfert galaxies in IceCube data, NGC 1068 and NGC 4151, are consistent with the predicted relation. Once established with a larger population of sources, this luminosity–hardness
calibration would enable an independent, direct neutrino cosmology.
\end{abstract}

\maketitle

\textit{Introduction.}---Distances in cosmology have so far been measured almost entirely with photons. Parallaxes, Cepheid variables or the tip of the red giant branch, and type Ia supernovae form a ladder in which each rung calibrates the next~\cite{Riess:2021jrx,Freedman:2019jwv}, while the cosmic microwave background and baryon acoustic oscillations use the sound horizon as a standard ruler~\cite{Planck:2018vyg,DESI:2024III}. All of them rely on electromagnetic observations, each with its own systematics; the local ladder, for instance, must correct the standard candles for dust extinction and metallicity, the crowding of the photometry in distant host galaxies, and the cross-calibration of photometric zero points between instruments. Whether such effects contribute to the tension between local and early-Universe determinations of the Hubble constant is still debated~\cite{DiValentino:2021cqg,Freedman:2021hub,Riess:2024jwst,Freedman:2024eph}. Gravitational waves from compact binary mergers, proposed as standard sirens~\cite{Schutz:1986gp,Holz:2005df}, have provided distances measured with a different messenger~\cite{LIGOScientific:2017adf}. Here we show that high-energy neutrinos can provide a third messenger for cosmic distances, one that measures different observables and probes different physics than gravitational waves and photons, with systematics largely independent of theirs.
\begin{figure}[t!]
\includegraphics[width=\columnwidth]{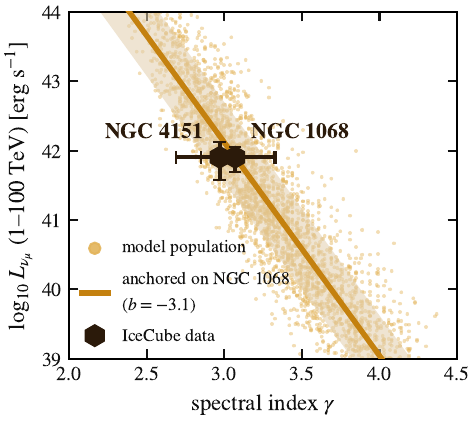}
\caption{Neutrino luminosity versus spectral index for Seyfert galaxies in the coronal model. The line shows the median slope of an ensemble of populations drawn over broad ranges of coronal parameters (Table~\ref{tab:params} of the Supplemental Material), and the band its $\pm1\sigma$ intrinsic scatter. The model does not predict the zero point of the ladder, which is calibrated on NGC~1068; the dots show a representative population of the ensemble, shifted to the same zero point. NGC~1068 and NGC~4151, the brightest Seyfert galaxies in IceCube data, are shown with the published IceCube fits~\cite{IceCube:HardXAGN}, converted to the reference response of the model (Sec.~\ref{sec:distances}), at their Cepheid distances~\cite{Markham2026NGC1068,Yuan2020NGC4151}; the position of NGC~4151 relative to the band is thus a first consistency check.}
\label{fig:relation}
\end{figure}

 The IceCube collaboration has identified the Seyfert galaxy NGC~1068 as a steady source of TeV neutrinos~\cite{IceCube:2019cia,IceCube:2022der}, and evidence is accumulating that X-ray-bright Seyfert galaxies form a population of neutrino sources~\cite{IceCube:2025gdd,Abbasi:2026oux}. In these galaxies, the neutrinos are thought to be produced in the corona, the hot, magnetized plasma just above the accretion disk that produces their X-rays. Turbulence or magnetic reconnection there can accelerate protons, which then collide with the dense photon fields and the gas of the corona and produce mesons that decay into neutrinos, while the accompanying gamma rays are absorbed before they escape~\cite{Murase:2019vdl,Inoue:2019yfs,Kheirandish:2021wkm,Murase:2022dog,Fiorillo:2023dts,Padovani:2024ibi}. We recently proposed to use the correlation between the neutrino and X-ray luminosities of these galaxies to make the first measurement of the Hubble constant with neutrinos~\cite{Herrera:2026now}. A global network of neutrino telescopes is expected to reduce the uncertainty significantly ~\cite{Zhelnin:2026road}. This method relies on X-ray fluxes and on the corrections for their absorption in the host galaxies, so its ultimate sensitivity reach is still partly limited by electromagnetic systematics. A distance measured with neutrinos alone requires the neutrino observables themselves to reveal how luminous a source is, in the same way that the width of the light curve of a type Ia supernova reveals its peak brightness~\cite{Phillips1993}, the standardization that led to the discovery of the accelerated expansion of the Universe~\cite{Riess:1998cb,Perlmutter:1999sc}.

The reach of a neutrino distance is not limited by its messenger. Neutrinos are neither deflected nor appreciably absorbed on their way to us, and they escape regions that are opaque to photons, such as obscured galactic nuclei. The reach of a neutrino ladder is instead set by the sensitivity of neutrino telescopes, and its calibration requires anchors. Moreover, the luminosity distance measured with a given messenger depends on how that messenger propagates. For instance, the ratio of gravitational-wave to electromagnetic distances tests the propagation of gravitational waves on cosmological scales~\cite{Belgacem:2018lbp}, and the ratio of neutrino to electromagnetic distances tests the propagation of neutrinos, the only massive particles of the Standard Model that reach us undeflected from cosmological distances. Neutrino sources are also steady, whereas each gravitational-wave event is observed only once, so that their distances improve as exposure accumulates. They reside in known galaxies, some of which, such as NGC~1068 and NGC~4151, have Cepheid distances~\cite{Markham2026NGC1068,Yuan2020NGC4151}, so that the neutrino and photon distances of the same object can be compared directly. Finally, neutrino emission from the corona is expected to be nearly isotropic and escapes Compton-thick nuclei. The inferred luminosity therefore depends neither on the orientation of the source, which is degenerate with distance for gravitational waves~\cite{Nissanke:2010sir,LIGOScientific:2017adf}, nor on its obscuration, which limits X-ray distances through uncertain absorption corrections~\cite{Ricci:2017bat,Herrera:2026now}.

We show that, if high-energy neutrinos are produced in the coronae of accreting supermassive black holes, their spectra encode their luminosities (Fig.~\ref{fig:relation}). We begin by showing that the maximum proton energy sets both the neutrino luminosity and the spectral index measured by a neutrino telescope, and that black hole masses set the normalization that the spectrum alone cannot fix. We then construct a neutrino distance ladder, estimate its reach with future neutrino telescopes, and discuss how it can test the opacity of the Universe to high-energy neutrinos.

\begin{figure}[t]
\includegraphics[width=\columnwidth]{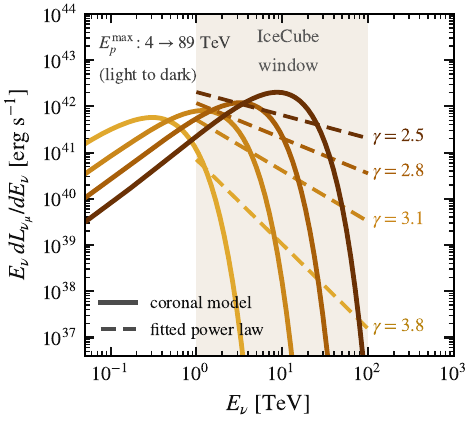}
\caption{Corona-model $\nu_\mu+\bar\nu_\mu$ spectra of an NGC~1068-like source for increasing maximum proton energy (light to dark lines). Dashed lines show the power laws fitted within the 1--100~TeV window (shaded band). As the cutoff moves to higher energies, the fitted spectrum hardens and the in-band luminosity increases.}
\label{fig:spectra}
\end{figure}

\textit{Neutrino luminosity and spectral index in coronal models.}---In the coronae of Seyfert galaxies, protons are thought to be accelerated by magnetized turbulence or magnetic reconnection, until energy losses on the dense photon and gas fields, or escape from the corona, halt the acceleration at a maximum energy $\Emax$~\cite{Murase:2019vdl,Inoue:2019yfs,Kheirandish:2021wkm,Murase:2022dog,Fiorillo:2023dts,Padovani:2024ibi}. The resulting neutrino spectrum peaks near $\sim 0.05\,\Emax$ and falls steeply above it. The energy window in which IceCube is most sensitive to such sources, roughly 1--100~TeV~\cite{IceCube:2022der,Abbasi:2026ehs}, usually lies on the falling side of the spectrum. A higher $\Emax$ therefore places the cutoff further above the window, so that the power law fitted within the window is harder and a larger fraction of the neutrino power falls inside it, as shown in Fig.~\ref{fig:spectra}. The fitted spectral index $\gamma$ thus traces the position of the cutoff relative to the detector window, and the luminosity and the hardness of a source are driven by the same underlying variable, in analogy to how the $^{56}$Ni mass largely sets both the peak brightness and the decline rate of a type Ia supernova~\cite{Kasen:2006ce}. Heavier cosmic-ray nuclei, if accelerated, would be partly or fully photodisintegrated in the coronal radiation field, and the energy of their neutrinos tracks the energy per nucleon, which fragmentation preserves~\cite{Esmaeili:2026nuclei,Yuan:2026nuclei}. The argument thus applies to hadronic cosmic rays of any composition, with $\Emax$ the maximum energy per nucleon.
To quantify this effect we use our own implementation of the one-zone corona model of Ref.~\cite{Saurenhaus:2025ysu}, which builds on Ref.~\cite{Murase:2019vdl}, accelerates protons by turbulence and reproduces the measured neutrino spectrum of NGC~1068 (Sec.~\ref{sec:model}). Models in which magnetic reconnection accelerates the protons~\cite{Fiorillo:2023dts} also cut the spectrum off at a maximum proton energy, and could be treated in the same way. In this model the photon fields, the gas density and the magnetic field follow from the X-ray luminosity and the Eddington ratio, and the proton spectrum is normalized to a fraction of the thermal pressure. We fold each model spectrum with the public IceCube effective area~\cite{Abbasi:2026ehs} at declination $\delta=0$, close to that of NGC~1068, and fit it with a power law, as in a point-source analysis. Because the coronal spectrum is curved, the fitted index depends on the detector response, so we define $\gamma$ for this reference response; for real data, each source would be fitted with a common curved template through its own response and converted to the reference index and band flux (Sec.~\ref{sec:model}). We generate populations of Seyfert galaxies with turbulence strengths, coronal sizes, turbulence spectra, magnetizations, black hole masses and cosmic-ray loadings drawn over broad ranges, not centred on the values that reproduce NGC~1068, and keep the populations whose spectra are as soft as those observed, with a median index of at least 2.5~\cite{IceCube:2022der,IceCube:HardXAGN,IceCube:2025gdd,Abbasi:2026oux} (Table~\ref{tab:params}). In all of them, the sources follow
\begin{equation}
\log_{10}\Lnu=a+b\,(\gamma-3)\pm\sigma_{\rm int},
\label{eq:relation}
\end{equation}
where we define $\Lnu$ as the $\nu_\mu+\bar\nu_\mu$ luminosity in the 1--100~TeV band, $a$ and $b$ are the zero point and the slope of the relation, and $\sigma_{\rm int}$ is its intrinsic scatter, the dispersion of individual sources about the relation (Fig.~\ref{fig:relation}). The 1--100~TeV band, which roughly brackets the sensitivity of IceCube to such soft spectra, is a convention. Since the index is fitted to the full count spectrum, changing the band shifts each luminosity by a known, nonlinear function of $\gamma$, so that the relation must be recalibrated in the new band. The measured flux transforms in the same way, so that distances do not depend on the choice of band, provided that anchors and distant sources are analysed in the same one. Also, the intrinsic scatter is not an uncertainty on the zero point: the error on $a$ decreases as more sources are averaged, whereas $\sigma_{\rm int}$ limits how well the luminosity of any single source can be predicted from its spectrum. Like $a$ and $b$, it is fitted to the data rather than fixed by the model. The slope is negative in every accepted population, with a median $b\simeq-3.1$. It flattens only when the maximum proton energy exceeds a PeV and the window samples the rising side of the spectrum, which yields indices of about 2 or harder, unlike those measured.

Importantly, the relation follows from coronal acceleration. If the neutrinos are instead produced in AGN-driven outflows~\cite{Lamastra:2016axo,Peretti:2023ufo,Huang:2024outflow}, in a starburst~\cite{Eichmann:2022lxh} or in a jet~\cite{Cerruti:2018tmc,Gao:2018mnu}, the IceCube window samples a different part of the spectrum, and we do not expect a relation of this kind (Sec.~\ref{sec:sites}), although other production sites could yield luminosity--hardness trends of their own. A measurement of the slope would therefore also test where the neutrinos are produced.

\textit{Normalization of the relation: black hole mass and surrounding gas.}---The scatter about Eq.~\eqref{eq:relation}, of about 0.6~dex, has a clear physical origin, and its size depends on how much the coronal parameters vary from source to source. Within each population we allow a scatter of 0.9~dex in black hole mass at fixed X-ray luminosity, motivated by the observed spread of Eddington ratios~\cite{Mayers:2018}, of 0.2--0.4~dex in cosmic-ray loading and of up to 0.2~dex in turbulence strength; a narrower ensemble centred on NGC~1068 gives nearly the same scatter, and the free parameters of the model, their ranges and the justifications for them are listed in Table~\ref{tab:params}. The spectrum determines where the cutoff lies, but not how much power is injected below it, so that two coronae with identical spectra may differ in luminosity. This is a degeneracy rather than a circularity, because the relation remains usable with the index alone, but any additional observable that tracks the injected power reduces the scatter.

\begin{figure}[t]
\includegraphics[width=\columnwidth]{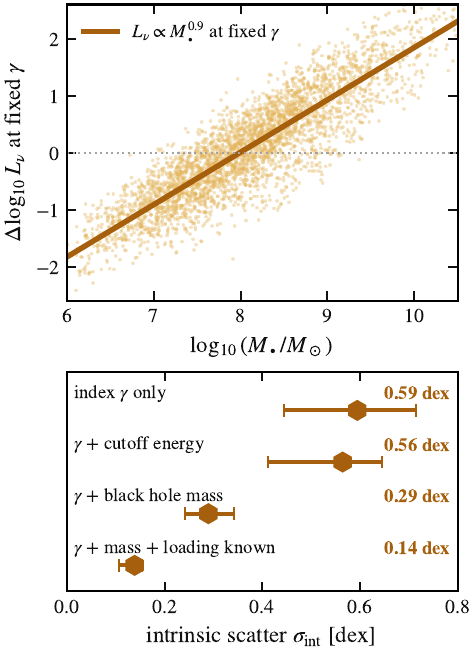}
\caption{Dependence of the neutrino luminosity on the black hole mass. Top: Luminosity at fixed spectral index versus black hole mass in the corona ensemble; the line is a fit to all populations pooled, while the median coefficient over populations is $c=1.02$. Bottom: Intrinsic scatter of the relation for successive standardizations: the spectral index alone, the index and the fitted cutoff energy, the index and the black hole mass, and the latter with the cosmic-ray loading known.}
\label{fig:mass}
\end{figure}

In coronal models, the injected power is set by the size of the calorimeter. At fixed coronal radius in Schwarzschild radii, $r_c=R_c/R_S$, and Thomson depth $\tau_T=n_p\sigma_TR_c$~\cite{Murase:2019vdl,Saurenhaus:2025ysu}, the coronal radius grows with the black hole mass $M_\bullet$, the proton density falls as $M_\bullet^{-1}$ and the virial temperature of the protons stays fixed, so that the thermal energy of the corona, $\propto n_pkT_pR_c^3$, and the cosmic-ray energy, a fraction of it, grow as $M_\bullet^2$, while the rates at which protons lose energy to photons and gas fall with the coronal size (Sec.~\ref{sec:model}). In the ensemble, the net result is that at fixed spectral index the luminosity grows almost linearly with the black hole mass [Fig.~\ref{fig:mass}, top], and including the mass as a second variable,
\begin{equation}
\log_{10}\Lnu=a+b\,(\gamma-3)+c\,\log_{10}\!\frac{M_\bullet}{10^{7.5}M_\odot}\pm\sigma_{\rm int},
\label{eq:relation2}
\end{equation}
a power law $L_\nu\propto M_\bullet^{\,c}$ at fixed index whose coefficient is fitted to the data, like the colour correction of type Ia supernovae~\cite{Tripp:1998}, reduces the intrinsic scatter by about a factor of two, to about 0.3~dex [Fig.~\ref{fig:mass}, bottom]. This value assumes that the coronal parameters are shared within each population; if every source drew its own parameters from the full ranges of Table~\ref{tab:params}, the scatter with the mass would be 0.45~dex (Sec.~\ref{sec:relation}). The remaining scatter reflects the source-to-source spread in cosmic-ray loading, which can only be measured with anchors. Interestingly, a second spectral parameter does not seem to help. Within the detector window the coronal spectrum has effectively one degree of freedom, so that a fitted cutoff energy carries nearly the same information as $\gamma$ and reduces the scatter only from 0.59 to 0.56~dex (Table~\ref{tab:twopar}). The mass term also removes the dependence of the zero point on the turbulence strength: with the index alone, coronae with weaker turbulence must be larger to reach a given cutoff, and lie higher, whereas with the mass anchors and distant sources with different turbulence share one relation. A difference in the mean cosmic-ray loading between anchors and distant sources would remain, and would not average out: it shifts the zero point, and must be kept below about 0.04~dex for a 5\% measurement of $H_0$. Black hole masses can be measured without knowing the distance, from reverberation lags and line widths~\cite{Peterson:2004rm} or stellar velocity dispersions~\cite{Kormendy:2013dxa}, so that the ladder still contains no photon flux; estimators that use a luminosity, such as single-epoch or X-ray-variability masses~\cite{McHardy:2006ag}, depend on distance and may not be used.

The gas surrounding the corona acts on the same normalization. Protons that escape the corona may collide with the gas of the torus or of broad-line clouds rather than with coronal photons~\cite{Huang:2024outflow,Li:2026blueprint}, adding a hadronuclear component that grows with the column density. Since these protons come from the same accelerator, their neutrinos share its cutoff. In our calculations the fitted index mean shiftis  below 0.01, while the luminosity at a given index increases with the column. A single crossing of the gas has a negligible effect. However, if magnetic trapping forces the protons to cross it many times, the mass correction loses part of its improvement and obscured sources lie above unobscured ones (Fig.~\ref{fig:pp} and Sec.~\ref{sec:relation}). The X-ray column density~\cite{Ricci:2017bat} absorbs part of this additional scatter, and anchors and distant sources with similar obscuration avoid the offset.

\begin{figure*}[t]
\includegraphics[width=\textwidth]{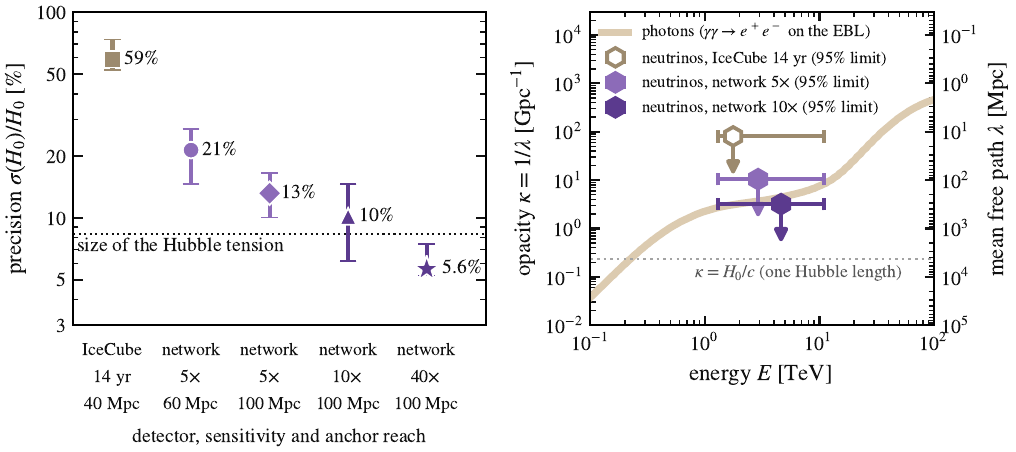}
\caption{Forecasts from mock catalogs (Sec.~\ref{sec:forecasts} of the Supplemental Material). Left: Precision on $H_0$ for the 14-year IceCube sample (northern sky, spectral index only), and for a full-sky global network of neutrino telescopes with flux sensitivities 5 (projected for the mid-2040s), 10 and 40 times that of the 14-year sample and black hole masses known to 0.2~dex. The bottom row gives the reach of the redshift-independent distances that define the anchors. Points are medians over 24 catalogs, and bars span the central 68\%. The dotted line marks the size of the Hubble tension, the 8\% difference between the Planck and SH0ES values~\cite{Planck:2018vyg,Riess:2021jrx}. Right: Opacity of the Universe, $\kappa=1/\lambda$, versus energy. The grey curve is the opacity to photons from pair production on the extragalactic background light~\cite{Dominguez:2010bv}. The points are the forecast 95\% upper limits on an energy-independent neutrino opacity, placed at the median energy of the detected events, with bars spanning their central 68\%. The dotted line marks one $e$-fold per Hubble length, $\kappa=H_0/c$.}
\label{fig:forecast}
\end{figure*}

\textit{Distances and the Hubble constant from neutrino spectra.}---A neutrino telescope measures, for each source, the energy flux $F_\nu$ in the band and the spectral index $\gamma$. The relation converts the index into a luminosity, and the inverse-square law, $L_\nu=4\pi d_L^2F_\nu$, then gives the luminosity distance,
\begin{equation}
\log_{10}d_L=\tfrac12\big[a+b\,(\gamma-3)-\log_{10}(4\pi F_\nu)\big],
\label{eq:dist}
\end{equation}
up to a small band correction at non-zero redshift. When the black hole mass information is included, the term $c\log_{10}(M_\bullet/10^{7.5}M_\odot)$ is added inside the bracket. Both $\gamma$ and $F_\nu$ are neutrino observables, and $\gamma$ does not depend on distance, so that, unlike correlations between two luminosities, this relation cannot be produced by a common factor of $d^2$.

The zero point $a$ is calibrated with anchors, namely sources with redshift-independent distances $d_{\rm A}$, from Cepheids, the tip of the red giant branch or surface brightness fluctuations. Inverting Eq.~\eqref{eq:dist}, each anchor gives $a=2\log_{10}d_{\rm A}+\log_{10}(4\pi F_\nu)-b(\gamma-3)$. Sources in the Hubble flow have distances $d_L=(c/H_0)D(z)$, where $D(z)=(1+z)\int_0^z dz'H_0/H(z')$ is the dimensionless luminosity distance, with $D\simeq z$ at low redshift, so that each of them gives $a+2\log_{10}H_0=2\log_{10}[cD(z)]+\log_{10}(4\pi F_\nu)-b(\gamma-3)$. Averaging each expression over its sample and subtracting the first from the second eliminates $a$,
\begin{align}
\log_{10}H_0 =\ &\big\langle\log_{10}[cD(z)]+\tfrac12\log_{10}F_\nu\big\rangle_{\rm HF}\nonumber\\
&-\big\langle\log_{10}d_{\rm A}+\tfrac12\log_{10}F_\nu\big\rangle_{\rm A}-\tfrac{b}{2}\,\Delta\langle\gamma\rangle,
\label{eq:H0}
\end{align}
where the brackets denote averages over the anchors (A) and over the Hubble-flow sources (HF), and $\Delta\langle\gamma\rangle=\langle\gamma\rangle_{\rm HF}-\langle\gamma\rangle_{\rm A}$. The absolute luminosity scale of the relation thus drops out, as the absolute magnitude of type Ia supernovae does in the supernova ladder. The relation enters only through its slope, which corrects the distant sources for their difference in mean index with respect to the anchors; distant sources are selected to be luminous, and are therefore harder. With the mass of Eq.~\eqref{eq:relation2}, a term $-\tfrac{c}{2}\,\Delta\langle\log_{10}M_\bullet\rangle$ corrects in the same way for their difference in mean mass.

Each source estimates $a$, or $a+2\log_{10}H_0$, with a variance $V=\sigma_{\rm int}^2+b^2\sigma_\gamma^2+\sigma_{\log F}^2$, where $\sigma_\gamma$ and $\sigma_{\log F}$ are the measurement errors on the index and on the flux, here taken as uncorrelated. With the black hole mass, $b$ is the index coefficient of Eq.~\eqref{eq:relation2}, about $-1.2$ rather than $-3.1$, and $\sigma_{\rm int}$ includes the mass errors. The two averages in Eq.~\eqref{eq:H0} then have variances $V/N_{\rm A}$ and $V/N_{\rm HF}$ for $N_{\rm A}$ anchors and $N_{\rm HF}$ distant sources, and since $\log_{10}H_0$ is half their difference,
\begin{equation}
\sigma(\ln H_0)\simeq\frac{\ln10}{2}\sqrt{\frac{V}{N_{\rm A}}+\frac{V}{N_{\rm HF}}},
\label{eq:floor}
\end{equation}
neglecting the errors on $b$, on the anchor distances and from peculiar velocities. The measurement errors decrease as detectors become more sensitive, but the intrinsic scatter does not. A single anchor therefore sets a floor of $(\ln10/2)\,\sigma_{\rm int}\simeq0.7$ on $\sigma(\ln H_0)$, regardless of the detector and of the number of distant sources. The number of anchors is, however, limited by nature: within 40~Mpc, the reach of Cepheid and tip-of-the-red-giant-branch distances, the local X-ray luminosity function~\cite{Ueda:2014tma} predicts only about 27 Seyfert galaxies with $L_X>10^{42}$~erg~s$^{-1}$ on the whole sky, which bounds $\sigma(H_0)/H_0$ from below at about 8\% for $\sigma_{\rm int}=0.36$~dex even if all of them were detected.

The two brightest neutrino Seyfert galaxies in the northern sky provide a first illustration. Since the model does not predict the zero point of the relation, one of them must serve as an anchor. Taking NGC~1068 as the anchor, NGC~4151 lies 0.3~dex below the relation, well within its intrinsic scatter (Fig.~\ref{fig:relation}), and its spectrum places it at $22^{+106}_{-18}$~Mpc, consistent with its Cepheid distance of 15.8~Mpc, with a large uncertainty set by the error on its spectral index (Sec.~\ref{sec:distances} of the Supplemental Material). Two sources cannot yet test the slope. Moreover, the index of NGC~1068 ranges from 3.1 to 3.4 between IceCube analyses~\cite{IceCube:2022der,IceCube:HardXAGN,IceCube:2025gdd}, comparable to its quoted error, which shows that a distance ladder requires all of its sources to be fitted within one analysis and with one spectral model. Extending this test to the Seyfert galaxies of both hemispheres with redshift-independent distances~\cite{Bentz:2019ngc6814,Yuan:2021ngc4051,Thim:2004ngc4395,Robinson:2021tfagn} is left for future work; here we focus on presenting the idea and method and on a first consistency check with the two brightest Seyfert galaxies.

\textit{Prospects for future neutrino telescopes.}---We forecast the reach of the method with mock catalogs that follow the whole chain from sources to $H_0$ (Fig.~\ref{fig:forecast} and Sec.~\ref{sec:forecasts}). Seyfert galaxies with $L_X>10^{42}$~erg~s$^{-1}$ fill the volume out to $z\simeq0.05$ with the local X-ray luminosity function~\cite{Ueda:2014tma}, and each catalog draws one coronal population from the ensemble, which assigns every source a spectral index, neutrino luminosity and black hole mass. The neutrino luminosity scale is fixed by the three Seyfert galaxies seen at about $3\sigma$ or more in 14 years of IceCube data, NGC~1068, NGC~4151 and CGCG~420-015~\cite{IceCube:2022der,IceCube:HardXAGN,IceCube:2025gdd}, and a detector with flux sensitivity $f$ detects every source with $F_\nu\geq F_{\rm th}/f$, where $F_{\rm th}$ is the flux threshold for a $3\sigma$ detection in that sample. All sources with redshift-independent distances are anchors, and those at $z>0.023$ are in the Hubble flow. Each catalog is fitted with a hierarchical likelihood in which the measured index, mass and luminosity of every source are Gaussian about Eq.~\eqref{eq:relation2}, with the intrinsic scatter and the measurement errors, the masses known to 0.2~dex, added in quadrature (Sec.~\ref{sec:e2e}). The likelihood includes both the detections and the non-detections of the X-ray-selected parent sample, so that the flux limit, which depends on the mass through the luminosity, is modelled consistently for a detector with a known threshold. With either Gen2 or a global network, the slope can be detected from the data alone, which would establish the relation empirically before it is used to measure distances.

With the present sky, two nearby anchors (NGC~1068 and NGC~4151) and one Hubble-flow source, the 14-year IceCube sample constrains $H_0$ only weakly, to about 60\%. The supply of anchors then sets the precision. A full-sky global network with five times the sensitivity of IceCube, as projected for the mid-2040s~\cite{Schumacher:2025qca,Mukhopadhyay:2026hidden}, detects about six anchors within 60~Mpc, close to the reach of the tip of the red giant branch observed with JWST~\cite{Newman:2024trgb}, and measures $H_0$ to about 21\%. Extending redshift-independent distances to the Seyfert hosts within 100~Mpc, for instance with surface brightness fluctuations~\cite{Blakeslee:2021sbf}, brings this to 13\%. A full-sky global network with ten times the sensitivity of IceCube measures $H_0$ to 10\%, and one with forty times the sensitivity to 5.6\%, with anchors within 100~Mpc; with anchors within 40~Mpc, even the latter stalls near 14\%. These forecasts are conditional on the coronal ensemble: if the coronal parameters varied from source to source over the full ranges of Table~\ref{tab:params}, scaling them with the larger scatter suggests a degradation by a factor of about 1.4. Without the mass, the same catalogs give 11\% at $f=40$, and masses known to 0.35~dex, as from stellar velocity dispersions, give 7\%. 

We have not set theory priors on the coefficients of Eq.~\eqref{eq:relation2} for the main analysis. Doing so would narrow the posteriors by up to 10\% and move $H_0$ by about 3\% in individual catalogs. A 5\% measurement therefore requires more than forty times the sensitivity of IceCube over the full sky, together with distances to a few hundred Seyfert hosts. Current projections give $f\simeq5$ by the mid-2040s for a global network of IceCube-Gen2~\cite{IceCube-Gen2:2020qha}, KM3NeT~\cite{KM3NeT:2024paj}, Baikal-GVD~\cite{Baikal-GVD:2018}, P-ONE~\cite{P-ONE:2020ljt} and the proposed multi-cubic-kilometre telescopes TRIDENT~\cite{Ye:2022vbk}, HUNT~\cite{Huang:2023hunt} and NEON~\cite{Zhang:2024neon}~\cite{Schumacher:2025qca,Saurenhaus:2026global}. This network can thus measure $H_0$ to 10--20\% by the mid-2040s, and better with continued exposure, while a 5\% measurement requires longer exposures or larger instruments than those currently planned. At this level, two effects must be controlled that do not average down: a difference in the mean zero point between anchors and distant sources, and the Gaussian approximations to the per-source likelihood and to the population, which in our tests bias $H_0$ by a few percent and make the intervals of the larger networks narrow. The latter should be replaced by event-level likelihoods and a flexible population model or calibrated with simulations, as in supernova cosmology. A neutrino measurement of $H_0$ will have statistical weight on the Hubble tension in the coming years, but a resolution is not expected unless its central value lies far from both the Planck and SH0ES values~\cite{Planck:2018vyg,Riess:2021jrx}. It would, however, provide an end-to-end test of the distance scale with a messenger that shares with the photon ladder only the redshifts and the calibration of its anchors.

\textit{Opacity of the Universe to high-energy neutrinos.}---A neutrino distance ladder also probes a quantity that no photon ladder can access, namely whether neutrinos survive their propagation. We define the neutrino opacity of the Universe as the inverse mean free path, $\kappa_\nu(E)=1/\lambda_\nu(E)=\sum_i n_i\sigma_i(E)$, for scattering or absorption on targets of number density $n_i$ and cross section $\sigma_i$, with the inverse decay length added for unstable neutrinos, so that a flux is attenuated as $e^{-\tau_\nu}$ with $\tau_\nu=\int\kappa_\nu\,dl$. The analogous quantity for photons, $\kappa_\gamma(E)$, is dominated at TeV energies by pair production on the extragalactic background light. If neutrinos are attenuated, sources appear progressively farther away, by a factor $e^{\kappa_\nu d/2}$ for a constant opacity, and with $H_0$ taken from other probes the distant sources constrain $\kappa_\nu$. In the same mock catalogs, with $H_0$ fixed, the 14-year IceCube sample, with the observed two nearby and one distant detection, constrains $\kappa_\nu$ only weakly, below about 80~Gpc$^{-1}$ ($\lambda_\nu\gtrsim12$~Mpc). A global network with five times the sensitivity of IceCube and anchors within 60~Mpc would bound it below about 10~Gpc$^{-1}$ at the few-TeV energies of the detected events, that is, exclude mean free paths shorter than about 100~Mpc, and a full-sky global network with ten times the sensitivity of IceCube and anchors out to 100~Mpc below about 3~Gpc$^{-1}$, or $\lambda_\nu\gtrsim310$~Mpc. The latter is comparable to the opacity of the Universe to photons of the same energy, [Fig.~\ref{fig:forecast}, right, and Sec.~\ref{sec:opacity}]. This would provide a direct test of neutrino scattering on dark matter~\cite{Arguelles:2017atb,Cline:2022qld,Ferrer:2023txs}, of neutrino decay~\cite{Beacom:2002vi,Bustamante:2016ciw}, and of scattering on the cosmic neutrino background~\cite{Murase:2019xqi} over cosmological distances. Scattering on relic neutrinos probes the product of their number density and of the cross section, and since this density grows as $(1+z)^3$, a ladder reaching higher redshifts would be increasingly sensitive to it. Relic neutrinos could also add to the flux of the sources themselves: cosmic rays in and around the sources scatter on relic neutrinos, or on supernova neutrinos in environments rich in both~\cite{Herrera:2025snboost}, and boost them to high energies~\cite{CiscarMonsalvatje:2024tvm,Herrera:2024boosted}. This channel adds a larger flux of neutrinos than photons, but matters only for enhanced relic densities~\cite{Smirnov:2022sfo,Cline:2026nudm}, which the ratio of neutrino to photon distances would then constrain. Furthermore, for sources with both a neutrino and a photon distance, the ratio of the two must be unity. Photon absorption, neutrino attenuation, evolution of the relation and selection effects depend differently on distance, luminosity and obscuration, so that the two messengers can test each other, for instance in scenarios where dark matter around the central black hole attenuates photons and neutrinos differently~\cite{Ferrer:2023txs,Herrera:2025ngc}.

\textit{Conclusions.}---We have proposed that the spectra of high-energy neutrinos from Seyfert galaxies can be used to infer their luminosities, and hence their distances. If the neutrinos are produced in coronae, brighter sources have harder spectra, because the maximum proton energy sets both the luminosity and the spectral index within the detector window. The black hole mass sets the normalization that the spectrum cannot fix by itself, and the remaining scatter, due to the cosmic-ray loading, can be measured with anchors. With NGC~1068 as an anchor, the spectrum of NGC~4151 already gives a distance consistent with its Cepheid value, within large uncertainties.

Our proposal also has caveats. The fitted index of a curved spectrum depends on the detector response, so all sources should be fitted with a common rest-frame spectral template folded through their own response. Anchors are nearby and less luminous than the distant sources, so the relation must be tested for drifts with luminosity and redshift. A drift with luminosity or distance would appear in the residuals of the Hubble-flow sources, but a constant offset between anchors and distant sources is degenerate with $H_0$ and must be bounded by modelling the two populations. The anchors also inherit the calibration of the Cepheid, TRGB or surface-brightness-fluctuation distances, so that the neutrino ladder shares its first rung with the photon ladder. Finally, our predictions rely on one class of corona models. The sign of the slope follows from a cutoff moving through a fixed detector window, but its value and the mass coefficient depend on how coronae accelerate protons and load cosmic rays, and for this reason both should be fitted from data rather than assumed.

Further establishing this correlation, and building a neutrino distance ladder, requires a single analysis of all sources, redshift-independent distances to the Seyfert hosts beyond 60~Mpc, and the sensitivity of a global network of neutrino telescopes. The scientific return would justify this effort. With these ingredients, neutrinos would measure $H_0$ independently of photon fluxes, potentially helping to resolve the Hubble tension with orthogonal systematics, test the transparency of the Universe to high-energy neutrinos, and provide a second distance to sources also observed with photons. A measurement of the relation would moreover show that the neutrino spectrum of an active galactic nucleus records its hadronic power, constraining cosmic ray acceleration scenarios.

Beyond these applications, a neutrino distance scale would enable a new form of observational cosmology, made directly with neutrinos, with possibilities that the present author still finds difficult to anticipate.
\vspace{3mm}

\begin{acknowledgments}
We thank Francis Halzen for useful feedback on this manuscript, in particular on making us aware that $pp$ interactions may introduce scatter in the proposed neutrino distance ladder, which led us to quantify the effect in Sec.~\ref{sec:pp} of the Supplemental Material. This work was supported by the Neutrino Theory Network Fellowship with contract number
726844.
\end{acknowledgments}

\bibliography{refs,refs_additions}

\clearpage
\onecolumngrid
\clearpage
\begin{center}
{\large\bfseries Supplemental Material: Cosmic Distances from Neutrino Spectra}
\end{center}
\setcounter{equation}{0}\setcounter{figure}{0}\setcounter{table}{0}\setcounter{section}{0}
\renewcommand{\thefigure}{S\arabic{figure}}
\renewcommand{\thetable}{S\arabic{table}}
\renewcommand{\theequation}{S\arabic{equation}}
\renewcommand{\thesection}{S\arabic{section}}
\setcounter{secnumdepth}{3}

\section{Coronal model for proton acceleration and neutrino production}
\label{sec:model}
We use our own implementation of the one-zone corona model of Ref.~\cite{Saurenhaus:2025ysu}, which builds on Ref.~\cite{Murase:2019vdl}. The corona, its photon fields, the acceleration and escape timescales and the proton spectrum follow Eqs.~(1)--(19) of Ref.~\cite{Saurenhaus:2025ysu}; the interaction rates and the neutrino production, which Ref.~\cite{Saurenhaus:2025ysu} computes with the AM$^3$ code~\cite{Klinger:2023am3}, are approximated here as described below. The relation arises because a single variable, the maximum proton energy, moves the neutrino cutoff through the detector window; the other parameters set its slope and scatter, which enter the forecasts.

\textit{Corona and photon fields.} For an intrinsic 2--10~keV luminosity $L_X$, the black hole mass and the coronal radius are
\begin{equation}
M=2\times10^7M_\odot\left(\frac{L_X}{1.16\times10^{43}~{\rm erg\,s^{-1}}}\right)^{0.746},\qquad R_c=r_cR_S,
\end{equation}
as in Ref.~\cite{Murase:2019vdl}, where $R_S=2GM/c^2$, with a log-normal scatter of 0.9~dex in $M$ in population synthesis, motivated by the observed spread of Eddington ratios~\cite{Mayers:2018}. The bolometric luminosity $L_{\rm bol}$ follows from $L_X$ with a luminosity-dependent hard X-ray bolometric correction~\cite{Duras:2020}, and sets the Eddington ratio $\lambda_{\rm Edd}=L_{\rm bol}/L_{\rm Edd}$. The coronal X-ray spectrum is
\begin{equation}
\frac{dN}{dE}\propto E^{-\Gamma_X}e^{-E/E_{\rm cut}},\qquad\Gamma_X=0.167\log_{10}\lambda_{\rm Edd}+2.0,\qquad E_{\rm cut}=\left(150-74\log_{10}\lambda_{\rm Edd}\right)~{\rm keV},
\end{equation}
from the empirical relations of Refs.~\cite{Trakhtenbrot:2017bass,Ricci:2018bass}, with $\Gamma_X$ and $E_{\rm cut}$ limited to $[1.5,2.5]$ and $[20,500]$~keV; with the mass scatter below, about 15\% of the sources exceed the Eddington luminosity, where these relations are extrapolated, and the limits act on about 2\%, and the disk emits a multicolour spectrum with $L_{\rm disk}=0.5L_{\rm bol}$~\cite{Saurenhaus:2025ysu}. The Thomson depth, from the empirical relation of Ref.~\cite{Ricci:2018bass}, sets the proton density, the protons are virialized, and the magnetic field follows from the plasma beta $\beta$:
\begin{align}
\tau_T&=10^{(2.16-\Gamma_X)/1.062}\left(\frac{kT_e}{\rm keV}\right)^{-0.3},\qquad kT_e=\frac{E_{\rm cut}}{2},\qquad n_p=\frac{\tau_T}{\sigma_TR_c},\\
kT_p&=\frac{m_pc^2}{6r_c},\qquad B=\sqrt{\frac{8\pi n_pkT_p}{\beta}}.
\end{align}

\textit{Acceleration, losses and escape.} Protons are stochastically accelerated by turbulence, and escape by diffusion and by infall onto the black hole, on the timescales~\cite{Dermer:1996sto,Stawarz:2008mom,Murase:2019vdl}
\begin{equation}
t_{\rm acc}=\eta\left(\frac{c}{V_A}\right)^2\frac{R_c}{c}\left(\frac{E_p}{eBR_c}\right)^{2-q},\qquad
t_{\rm diff}=\frac{9}{\eta}\,\frac{R_c}{c}\left(\frac{E_p}{eBR_c}\right)^{q-2},\qquad
t_{\rm fall}=\frac{R_c}{\alpha V_K},
\end{equation}
where $\eta$ is the inverse turbulence strength, $q$ the turbulence spectrum, $\alpha$ the infall parameter, $V_A=B/\sqrt{4\pi m_pn_p}$ the Alfv\'en speed and $V_K=\sqrt{GM/R_c}$ the Keplerian speed. They lose energy by photomeson production, in a two-step approximation of the cross section and inelasticity~\cite{Atoyan:2003ab} with $\sigma\kappa=100~\mu$b from the threshold, 0.2~GeV in the proton rest frame, to 0.5~GeV and $72~\mu$b above, where the first value takes the cross section near the $\Delta$ resonance, 500~$\mu$b, rather than the 340~$\mu$b of Ref.~\cite{Atoyan:2003ab}, Bethe--Heitler pair production~\cite{Chodorowski:1992}, $pp$ collisions~\cite{Kelner:2006tc} and synchrotron emission, and the maximum energy $E_p^{\max}$ is the energy at which acceleration balances losses and escape,
\begin{equation}
t_{\rm acc}^{-1}=t_{p\gamma}^{-1}+t_{\rm BH}^{-1}+t_{pp}^{-1}+t_{\rm syn}^{-1}+t_{\rm diff}^{-1}+t_{\rm fall}^{-1}.
\end{equation}
For nuclei, the results apply with $E_p^{\max}$ replaced by the maximum energy per nucleon~\cite{Esmaeili:2026nuclei,Yuan:2026nuclei}.

\textit{Neutrino spectra and observables.} The proton spectrum has an exponential cutoff at $E_p^{\max}$ and is normalized to a cosmic-ray pressure that is a fraction $\epsilon_{\rm CR}$ of the thermal pressure~\cite{Murase:2019vdl,Saurenhaus:2025ysu},
\begin{equation}
\frac{dn_{\rm CR}}{dE_p}\propto E_p^{1-q}e^{-E_p/E_p^{\max}},\qquad P_{\rm CR}=\frac13\int dE_p\,E_p\frac{dn_{\rm CR}}{dE_p}=\epsilon_{\rm CR}\,n_pkT_p,
\end{equation}
where $dn_{\rm CR}/dE_p$ is the number of protons per unit volume and energy. This fixes the cosmic-ray energy stored in the coronal volume $V_c=4\pi R_c^3/3$; multiplied by the energy-loss rates, it gives the emitted power. In the usual approximation for the energy transferred to neutrinos~\cite{Waxman:1997ti,Kelner:2006tc}, the all-flavour neutrino luminosity per logarithmic energy interval is
\begin{equation}
E_\nu\frac{dL_\nu}{dE_\nu}=\Big[\tfrac38\,t_{p\gamma}^{-1}+\tfrac12\,t_{pp}^{-1}\Big]E_p^2\,V_c\frac{dn_{\rm CR}}{dE_p},\qquad E_\nu=0.05E_p,
\end{equation}
with $t_{pp}^{-1}=\kappa_{pp}n_p\sigma_{pp}c$, where $\kappa_{pp}\simeq0.5$ is the inelasticity of $pp$ collisions, the fraction of the proton energy lost per collision~\cite{Gaisser:2016uoy}, of which one third is $\nu_\mu+\bar\nu_\mu$. The relation $E_\nu=0.05E_p$ replaces the full production kernels~\cite{Kelner:2006tc,Kelner:2008ke}, which would smooth the cutoff of the neutrino spectrum and modify the fitted indices and the calibration coefficients; the mechanism, a cutoff moving through the detector window, is unchanged, but the quantitative effect on the scatter and the forecasts remains to be assessed. We fold the spectra with the public IC86 effective area~\cite{Abbasi:2026ehs} at declination $\delta=0$, and define $\gamma$ and $L_\nu$ as for observed sources: $\gamma$ is the index of the power law $\Phi_0(E_\nu/1~{\rm TeV})^{-\gamma}$ that best reproduces the shape of the counts expected through this reference response, $\Phi_0$ is fixed by matching the total expected counts through the same response, and
\begin{equation}
L_\nu=4\pi d_L^2\int_{1~{\rm TeV}}^{100~{\rm TeV}}dE_\nu\,E_\nu\,\Phi_0\left(\frac{E_\nu}{1~{\rm TeV}}\right)^{-\gamma}
\end{equation}
is its 1--100~TeV luminosity. For observed sources, the same convention would be applied to the spectral template fitted through each source's own response: both $\gamma$ and $\Phi_0$ are those of the power law that reproduces, through the reference response, the counts expected from the fitted template.

\textit{NGC~1068.} With $L_X=4.17\times10^{43}$~erg~s$^{-1}$, $r_c=5$, $\epsilon_{\rm CR}=0.5$ and $\eta\simeq100$, the model gives $\gamma=3.1$ and $L_\nu=4.6\times10^{41}$~erg~s$^{-1}$, compared with the measured $\gamma=3.10^{+0.26}_{-0.22}$ and $L_\nu=7.9^{+3.1}_{-3.0}\times10^{41}$~erg~s$^{-1}$ (Sec.~\ref{sec:distances}).

\begin{figure}[h]
\includegraphics[width=0.9\textwidth]{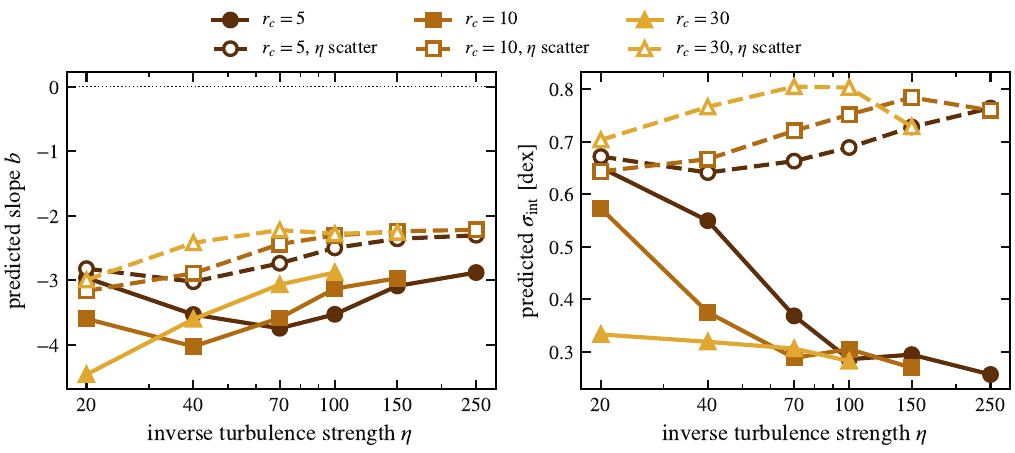}
\caption{Slope $b$ (left) and intrinsic scatter (right) of the $L_\nu$--$\gamma$ relation versus the inverse turbulence strength, for three coronal radii, without (filled) and with (open) a 0.15~dex source-to-source scatter in $\eta$. Each point is a population of 1500 sources with $q=5/3$, $\beta=1$, $\alpha=0.1$ and $\log L_X\in[42,44.5]$.}
\label{fig:regimes}
\end{figure}

\textit{Origin of the slope.} Moving the cutoff through the window at fixed $L_X$, $M$ and $\epsilon_{\rm CR}$ gives $b\simeq-1.4$; varying $L_X$ along $M(L_X)$ gives a steeper $b\simeq-3.3$, because larger coronae have both a higher $E_p^{\max}$ and more cosmic-ray energy. The slope remains negative from $L_X=10^{42}$ to $10^{47}$~erg~s$^{-1}$ and in every acceleration regime we examined (Fig.~\ref{fig:regimes}).

\section{Production sites}
\label{sec:sites}
The relation arises because the IceCube window samples the high-energy side of a spectrum whose cutoff, set by the maximum proton energy, also sets the in-band luminosity. In coronae, photon losses and diffusive escape limit $E_p^{\max}$ to between a few and a few hundred TeV~\cite{Murase:2019vdl,Saurenhaus:2025ysu}, the window samples the cutoff, and the slope is negative. If $E_p^{\max}$ exceeds a PeV, as in strongly magnetized or strongly turbulent coronae, the window samples the rising side of the spectrum, the indices approach $\gamma\simeq2$, and the relation flattens; such populations are excluded by the softness condition of Table~\ref{tab:params}. In large-scale outflows, disk winds and starbursts~\cite{Lamastra:2016axo,Peretti:2023ufo,Eichmann:2022lxh}, the cutoff lies far above the window, which samples the injected power law, so that no relation is expected. Interactions of outflows with clouds near the nucleus can instead accelerate protons only to $\sim100$~TeV~\cite{Huang:2024outflow}, so that the window samples a cutoff and a luminosity--hardness trend of their own may arise. In jets~\cite{Cerruti:2018tmc,Gao:2018mnu}, the spectrum peaks at PeV energies and the TeV index is set by the target photons. A negative slope in the X-ray-selected Seyfert population would therefore support coronal production, while a flat or positive one would point to other sites.

\section{Standardization and intrinsic scatter}
\label{sec:relation}
\subsection{Population ensemble}
We draw 600 populations of 250 sources each, with the parameters of Table~\ref{tab:params}. The ranges are broad and not centred on the values that reproduce NGC~1068; the only observational input is that a population must produce spectra as soft as those observed. Of the 511 populations with at least 30 visible sources, 250 meet this condition. All of them have a negative slope, with $b=-3.1^{+0.6}_{-0.8}$ and $\sigma_{\rm int}=0.58^{+0.12}_{-0.14}$~dex. The rejected populations have median indices of 2.2 and cutoffs above a PeV. A narrower ensemble centred on NGC~1068 gives nearly the same values, $b=-3.0^{+0.6}_{-0.5}$ and $\sigma_{\rm int}=0.63^{+0.13}_{-0.24}$~dex.

\begin{table}[h]
\centering
\renewcommand{\arraystretch}{1.2}
\begin{tabular}{p{0.30\textwidth}p{0.27\textwidth}p{0.37\textwidth}}
\hline\hline
parameter & range & motivation\\
\hline
\multicolumn{3}{l}{\emph{Each source}}\\
\raggedright X-ray luminosity $L_X$ (2--10~keV) & \raggedright $\log_{10}L_X$ uniform in $[42,45]$ & \raggedright Seyferts of X-ray-selected neutrino searches~\cite{Ricci:2017bat,IceCube:2025gdd} \tabularnewline
\raggedright black hole mass & \raggedright $M(L_X)$ with log-normal scatter & \raggedright spread of Eddington ratios~\cite{Mayers:2018} \tabularnewline
\raggedright loading $\epsilon_{\rm CR}=P_{\rm CR}/P_{\rm th}$, and $\eta$ & \raggedright log-normal about the population values, with $\epsilon_{\rm CR}\leq0.5$ & \raggedright source-to-source variations \tabularnewline
\multicolumn{3}{l}{\emph{Each population}}\\
\raggedright inverse turbulence strength $\eta$ & \raggedright log-uniform in $[5,1000]$ & \raggedright NGC~1068 needs $\eta\simeq100$ (Sec.~\ref{sec:model}) \tabularnewline
\raggedright coronal radius $r_c=R_c/R_S$ & \raggedright log-uniform in $[3,100]$ & \raggedright compact to extended coronae~\cite{Murase:2019vdl,Saurenhaus:2025ysu} \tabularnewline
\raggedright turbulence spectrum $q$ & \raggedright uniform in $[3/2,5/3]$ & \raggedright Kraichnan to Kolmogorov~\cite{Kraichnan:1965,Kolmogorov:1941} \tabularnewline
\raggedright plasma beta $\beta$ & \raggedright log-uniform in $[0.1,10]$ & \raggedright around $\beta=1$ of Refs.~\cite{Murase:2019vdl,Saurenhaus:2025ysu} \tabularnewline
\raggedright infall parameter $\alpha$ & \raggedright log-uniform in $[0.03,0.3]$ & \raggedright viscosity of accretion flows~\cite{Shakura:1973,King:2007alpha} \tabularnewline
\raggedright median loading & \raggedright log-uniform in $[0.03,0.5]$ & \raggedright minor to near equipartition~\cite{Murase:2019vdl,Saurenhaus:2025ysu} \tabularnewline
\raggedright scatter in $\eta$, $M$, $\epsilon_{\rm CR}$ & \raggedright $[0,0.2]$, $0.9$, $[0.2,0.4]$~dex & \raggedright the loading scatter sets most of $\sigma_{\rm int}$ once the mass is used \tabularnewline
\multicolumn{3}{l}{\emph{Selection}}\\
\raggedright visible sources & \raggedright $\gamma<4.4$, $L_\nu>10^{39}$~erg~s$^{-1}$ & \raggedright spectra a telescope can fit \tabularnewline
\raggedright accepted populations & \raggedright $\geq30$ visible, median $\gamma\geq2.5$ & \raggedright as soft as NGC~1068 and NGC~4151~\cite{IceCube:HardXAGN,IceCube:2025gdd} \tabularnewline
\hline\hline
\end{tabular}
\caption{Parameters of the coronal model for the population ensemble.}
\label{tab:params}
\end{table}

\subsection{Black hole mass as a second standardization variable}
We take 36 accepted populations, refit each spectrum with a power law and with a cut-off power law, and regress $\log_{10}L_\nu$ on successive variables (Table~\ref{tab:twopar}), up to
\begin{equation}
\log_{10}L_\nu=a+b\,(\gamma-3)+c\,x,\qquad x\equiv\log_{10}\frac{M}{10^{7.5}M_\odot}.
\end{equation}
The cutoff energy adds little: within the window the coronal spectrum has effectively one degree of freedom. The black hole mass enters with a coefficient $c=1.02^{+0.11}_{-0.09}$ at fixed $\gamma$, because at fixed $r_c$ and $\tau_T$ the cosmic-ray energy grows as $M^2$ ($R_c\propto M$, $n_p\propto M^{-1}$), while the photomeson and $pp$ loss rates fall with the coronal size; the value of $c$ is a numerical result of the ensemble rather than a simple scaling; with the mass, the index coefficient becomes $b\simeq-1.2$. The remaining scatter is that of the cosmic-ray loading. Errors $\sigma_m$ on the mass add in quadrature,
\begin{equation}
\sigma_{\rm eff}^2=\sigma_{\rm int}^2+c^2\sigma_m^2,
\end{equation}
so that 0.2~dex errors give an effective scatter of 0.36~dex, and 0.4~dex errors 0.50~dex. The X-ray luminosity would also reduce the scatter, but it depends on the distance and would halve the lever arm of the ladder.

\begin{table}[h]
\centering
\begin{tabular}{lc}
\hline\hline
standardization variables & $\sigma_{\rm int}$ [dex], median [16--84\%]\\
\hline
$\gamma$ & 0.59 [0.44, 0.71]\\
$\gamma$, cutoff energy & 0.56 [0.41, 0.65]\\
$\gamma$, black hole mass & 0.29 [0.24, 0.34]\\
$\gamma$, black hole mass, loading & 0.14 [0.11, 0.15]\\
\hline\hline
\end{tabular}
\caption{Intrinsic scatter of $\log_{10}L_\nu$ for successive standardizations, over 36 accepted populations.}
\label{tab:twopar}
\end{table}

\textit{Transportability.} If every source had its own coronal parameters, drawn from the full ranges of Table~\ref{tab:params}, the scatter would rise to 0.96~dex with the index alone and 0.45~dex with the mass, and to 0.18~dex with the loading also known. With the mass, the zero points of different populations no longer depend on the turbulence strength; what remains is the spread of the mean loading. A difference in mean loading between anchors and distant sources does not average out and shifts the zero point (Sec.~\ref{sec:forecasts}). With 0.2~dex mass errors, the effective scatter would be 0.49~dex instead of about 0.36~dex, which, scaling the forecasts of Sec.~\ref{sec:forecasts} with the scatter rather than regenerating them, would degrade them by a factor of about 1.4, for instance from 10\% to 14\% and from 5.6\% to 8\% for networks with $f=10$ and 40.

\subsection{Hadronuclear neutrinos from escaping protons}
\label{sec:pp}
\begin{figure}[h]
\includegraphics[width=\textwidth]{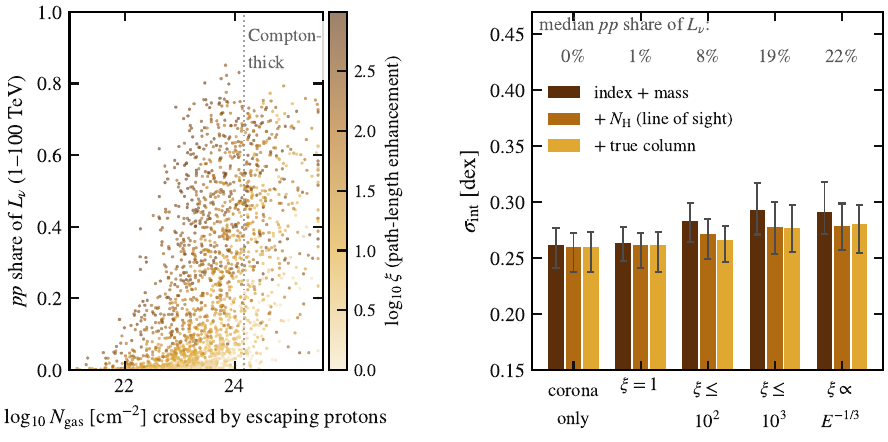}
\caption{Hadronuclear neutrinos from escaping coronal protons. Left: share of the 1--100~TeV luminosity from $pp$ collisions versus the column crossed, for $\xi\leq10^3$ (colour scale). Right: intrinsic scatter with the index and the mass, for four trapping scenarios, without and with a column-density term. Labels give the median $pp$ share.}
\label{fig:pp}
\end{figure}

Protons that escape the corona can collide with the surrounding gas of the torus or broad-line clouds~\cite{Huang:2024outflow,Li:2026blueprint}. The fraction of the escaping power that goes into $pp$ collisions is
\begin{equation}
f_{pp}=1-\exp\!\left(-\kappa_{pp}\,\sigma_{pp}\,\xi\,N_{\rm gas}\right),
\end{equation}
where $\kappa_{pp}\simeq0.5$ is the inelasticity of Sec.~\ref{sec:model}, $N_{\rm gas}$ is the column crossed and $\xi\geq1$ the path-length enhancement from magnetic trapping, so that $f_{pp}$ is the mean energy-loss fraction for a Poisson-distributed number of collisions. We draw $\log_{10}N_{\rm gas}$ from $\mathcal N(23.5,0.8)$, a covering factor $C\in[0.4,0.9]$, and a line-of-sight column $N_{\rm H}$ equal to $N_{\rm gas}$ with probability $C$. The $pp$ neutrinos share the cutoff of the coronal protons, but their spectrum has a different slope, since escape and the $pp$ cross section depend on energy. Adding them to the coronal spectrum and refitting the index on a grid of 0.005, the median shift is zero, the mean shift is below 0.005 in magnitude, 95\% of sources shift by less than 0.05 and none by more than 0.2, also when the $pp$ component carries more than 30\% of the in-band luminosity, so that it mainly raises the normalization (Fig.~\ref{fig:pp}). A mean shift of 0.005 would bias distances by less than 1\%, and the scatter and the obscuration offset below are unchanged by the finer fit. A single crossing contributes about 1\% of the in-band luminosity. With trapping, the share grows to 10--20\%, the scatter with the mass grows from 0.26 to 0.28--0.29~dex, and obscured sources lie about 0.06~dex above unobscured ones, which would bias $H_0$ by up to 7\% if anchors and distant sources differed entirely in obscuration, and proportionally less for similar obscured fractions. Adding $\log N_{\rm H}$ to the fit recovers about half of the extra scatter.

\section{Distances and the published IceCube fits}
\label{sec:distances}
The distance error per source is
\begin{equation}
\sigma(\log_{10}d_L)=\tfrac12\sqrt{\sigma_{\rm int}^2+b^2\sigma_\gamma^2+\sigma_{\log F}^2-2b\rho\,\sigma_\gamma\sigma_{\log F}},
\end{equation}
where $\rho$ is the correlation between the index and flux errors. At redshift $z$, the observed band corresponds to a higher rest-frame band, and the rest-frame luminosity in the 1--100~TeV band is~\cite{Hogg:2002kcorr}
\begin{equation}
L_\nu=4\pi d_L^2F_\nu\,(1+z)^{\gamma-2},
\end{equation}
a correction of about 0.02~dex at $z=0.05$ for $\gamma\simeq3$.

For NGC~1068 and NGC~4151 we use the IceCube fits of Ref.~\cite{IceCube:HardXAGN} and the Cepheid distances of Refs.~\cite{Markham2026NGC1068,Yuan2020NGC4151}, which give the luminosities of Table~\ref{tab:icfits}. Other analyses find $\gamma=3.2\pm0.2$~\cite{IceCube:2022der} and $3.4\pm0.2$~\cite{IceCube:2025gdd} for NGC~1068; the latter moves its predicted luminosity by about 0.9~dex, and only a common analysis of all ladder sources removes such differences. For NGC~4151, other analyses find $\gamma\simeq2.7$~\cite{IceCube:2024xraysey,IceCube:2025gdd}, consistent within the errors.

\begin{table}[h]
\centering
\renewcommand{\arraystretch}{1.3}
\begin{tabular}{lcccc}
\hline\hline
source & $\Phi_0$ at 1~TeV [$10^{-11}$~TeV$^{-1}$~cm$^{-2}$~s$^{-1}$] & $\gamma$ & Cepheid distance [Mpc] & $\log_{10}(L_\nu/{\rm erg\,s^{-1}})$\\
\hline
NGC~1068 & $4.02^{+1.58}_{-1.52}$ & $3.10^{+0.26}_{-0.22}$ & $10.72\pm0.52$ & $41.90^{+0.14}_{-0.21}$\\
NGC~4151 & $1.51^{+0.99}_{-0.81}$ & $2.83^{+0.35}_{-0.28}$ & $15.8\pm0.4$ & $41.93^{+0.22}_{-0.33}$\\
\hline\hline
\end{tabular}
\caption{Published IceCube fits~\cite{IceCube:HardXAGN}, Cepheid distances~\cite{Markham2026NGC1068,Yuan2020NGC4151} and the resulting 1--100~TeV luminosities.}
\label{tab:icfits}
\end{table}

Taking NGC~1068 as the anchor, with $(b,\sigma_{\rm int})$ from the ensemble and both indices converted to the reference response at $\delta=0$, which shifts that of NGC~4151, at $\delta\simeq+39^\circ$, by $+0.14$ and that of NGC~1068 by $-0.03$ (with luminosity changes below 0.03~dex), the spectrum of NGC~4151 places it at $22^{+106}_{-18}$~Mpc, consistent with its Cepheid distance. This is the median and 68\% interval of a Monte Carlo over the errors of Table~\ref{tab:icfits} and over the accepted populations, with $\log_{10}(d/d_{1068})=\tfrac12[\,b\,(\gamma_{4151}-\gamma_{1068})-\log_{10}(F_{4151}/F_{1068})\,]$ and a scatter of $\sqrt2\,\sigma_{\rm int}$ in the bracket; the error is dominated by the measured indices.

\section{Forecasts}
\label{sec:forecasts}
\subsection{Mock catalogs}
\label{sec:e2e}
Seyfert galaxies with $L_X>10^{42}$~erg~s$^{-1}$ fill the volume out to $z=0.05$ with the density of the local X-ray luminosity function~\cite{Ueda:2014tma}, $1.0\times10^{-4}$~Mpc$^{-3}$, that is about 27 sources within 40~Mpc and 420 within 100~Mpc on the whole sky. Each catalog uses one of 40 coronal populations of the ensemble, with $L_X$ drawn from the same luminosity function, so that the relation, its coefficients and its residuals are the model's own. The neutrino luminosity scale is set so that the 14-year IceCube sample detects three sources per hemisphere, as for NGC~1068, NGC~4151 and CGCG~420-015. A detector with sensitivity $f$ relative to that sample detects a source of flux $F_\nu$ if its test statistic exceeds 9, and then measures $\gamma$ and $\log_{10}L_\nu$ with correlated errors:
\begin{equation}
{\rm TS}=9\left(\frac{fF_\nu}{F_{\rm th}}\right)^2\geq9,\qquad\sigma_\gamma=\frac{1.2}{\sqrt{\rm TS}},\qquad\sigma_{\log L}=\frac{0.7}{\sqrt{\rm TS}},\qquad\rho=-0.5,
\end{equation}
which reproduces the published errors of NGC~1068 and NGC~4151. All sources have masses known to $\sigma_m=0.2$~dex, independent of distance. Anchors are the sources within a reach $D_{\rm A}$ of 40, 60 or 100~Mpc, with 5\% distance errors, and Hubble-flow sources those at $0.023<z<0.05$, with 300~km~s$^{-1}$ peculiar velocities. At these redshifts the mocks use the linear Hubble law, $d_L=cz/H_0$, both to generate and to fit the catalogs, so that the forecasts are self-consistent; an analysis of real data would use $d_L=(c/H_0)D(z)$, which exceeds $cz/H_0$ by 2--4\% over this range. Extending the Hubble flow to $z=0.1$ improves the precision on $H_0$ by 10--20\%, but the Gaussian model of the population then biases $H_0$ by 7--10\%, whereas the fit remains unbiased when the population is Gaussian. A deeper Hubble flow therefore requires a fit that models the population beyond this approximation.

The fit is hierarchical. Let $\ell_i$ be the logarithm of the neutrino luminosity computed with the distance assigned to source $i$: the anchor distance, or $cz_i/(70~{\rm km\,s^{-1}\,Mpc^{-1}})$ for a Hubble-flow source. The model is
\begin{equation}
\ell_i=a+b\,(\gamma_i-3)+c\,x_i+2h_i\log_{10}\frac{H_0}{70~{\rm km\,s^{-1}\,Mpc^{-1}}}+\epsilon_i,
\end{equation}
where $h_i=1$ for Hubble-flow sources and 0 for anchors, $\epsilon_i$ is Gaussian with variance $\sigma_{\rm int}^2$ plus the peculiar-velocity term $(2\sigma_{d,i}/\ln10)^2$, and $(\gamma_i,x_i)$ are bivariate normal with means $\mu_\gamma,\mu_x$, widths $s_\gamma,s_x$ and correlation $\rho_{\gamma x}$. Because the whole X-ray parent sample is used, detected and undetected sources both enter, as in hierarchical models of measurement errors and selection~\cite{Kelly:2007meas,Mandel:2019sel},
\begin{equation}
\mathcal L=\prod_{\rm detected}p(\hat\gamma_i,\hat x_i,\hat\ell_i)\,P\big(\ell_i>\ell_{{\rm min},i}\,\big|\,\hat\gamma_i,\hat x_i,\hat\ell_i\big)\prod_{\rm undetected}p(\hat x_i)\,P\big(\ell_i<\ell_{{\rm min},i}\,\big|\,\hat x_i\big),
\end{equation}
where hats denote measured values, $\ell_{{\rm min},i}$ is the threshold luminosity at the distance of source $i$, and all distributions are Gaussian. The flux limit, which depends on the mass through the luminosity, is therefore modelled consistently for a detector with a known flux threshold; for a real telescope, the detection probability also depends on the spectrum, the declination and the background, and must enter the likelihood in the same way. All ten parameters are free, with flat priors and a $1/H_0$ prior on $H_0$. When the fit model is exact, it recovers $H_0$ to within 3\%; the residual bias comes from the Gaussian approximation with flux-dependent errors, and would be removed by event-level likelihoods or calibrated with simulations. On the coronal populations, which are not Gaussian, the median offset in $H_0$ is within 4\% with anchors within 100~Mpc, but for $f\geq10$ the inferred values scatter between catalogs by up to 1.6 times the quoted precision, and the 68\% intervals contain the true value in about half of the catalogs. The precisions below are posterior widths, which a real analysis would calibrate with simulations.

\subsection{Forecast precision on $H_0$}
Simpler catalogs built from the published IceCube detections and fitted with the index alone detect the slope from the data at about $1\sigma$ with IceCube, $3.2\sigma$ with Gen2 and $3.8\sigma$ with a global network with $f=7$, so the relation can be established before it is used. Table~\ref{tab:e2e} and Fig.~\ref{fig:path5} give the precision on $H_0$. The supply of anchors sets it: within 40~Mpc only a few anchors are detected, and even a network with $f=40$ stalls near 14\%. A global network with $f=5$, as projected for the mid-2040s~\cite{Schumacher:2025qca}, reaches 21\% with anchors within 60~Mpc and 13\% within 100~Mpc. With anchors out to 100~Mpc, a global network with $f=10$ reaches 10\% and one with $f=40$ reaches 5.6\%. Without the mass the precision is worse by a factor of 1.5--2, and masses known to 0.35~dex cost about 20\%.

\begin{table}[h]
\centering
\begin{tabular}{lcccc}
\hline\hline
detector & anchor reach & anchors & Hubble flow & $\sigma(H_0)/H_0$\\
\hline
IceCube 14 yr (north, as observed) & 40~Mpc & 2 & 1 & 59\%\\
global network, $f=5$ & 40~Mpc & 2 & 24 & 28\%\\
 & 60~Mpc & 6 & 24 & 21\%\\
 & 100~Mpc & 14 & 22 & 13\%\\
global network, $f=10$ & 40~Mpc & 5 & 51 & 18\%\\
 & 100~Mpc & 21 & 48 & 10\%\\
global network, $f=20$ & 100~Mpc & 34 & 90 & 7.7\%\\
global network, $f=40$ & 40~Mpc & 8 & 178 & 14\%\\
 & 100~Mpc & 54 & 158 & 5.6\%\\
\hline\hline
\end{tabular}
\caption{Precision on $H_0$ from mock catalogs with the index and the black hole mass (medians over 24 catalogs; numbers of detected sources). The IceCube row uses the index alone, and the networks observe the full sky.}
\label{tab:e2e}
\end{table}

\subsection{Analytic error budget and the anchor floor}
\begin{figure}[h]
\centering\includegraphics[width=\textwidth]{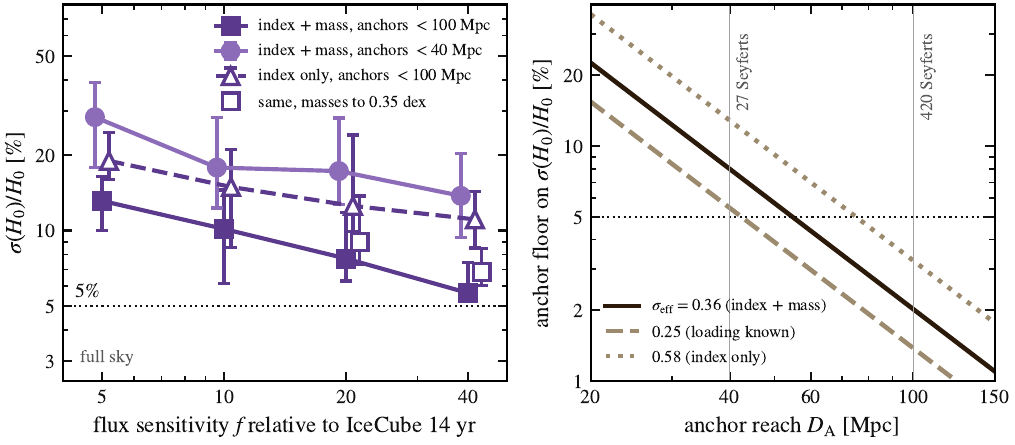}
\caption{Precision on $H_0$ and the floor set by the anchors. Left: precision from the mock catalogs versus flux sensitivity $f$ (full sky), with the index and the mass for anchors within 40 or 100~Mpc, and with the index only; open squares use masses known to 0.35~dex. Points are medians over 24 catalogs, and bars span the central 68\%. Right: floor set by the anchors, $(\ln10/2)\,\sigma_{\rm eff}/\sqrt{N_{\rm A}}$, for all Seyfert galaxies with $L_X>10^{42}$~erg~s$^{-1}$ within the anchor reach, assumed detected.}
\label{fig:path5}
\end{figure}

Each anchor estimates $a$ and each Hubble-flow source $a+2\log_{10}H_0$, with variance
\begin{equation}
V_i=\sigma_{\rm eff}^2+b^2\sigma_{\gamma,i}^2+\sigma_{\log F,i}^2-2b\rho\,\sigma_{\gamma,i}\sigma_{\log F,i}+\left(\frac{2\sigma_{d,i}}{\ln10}\right)^2,
\end{equation}
so that
\begin{equation}
\sigma^2(\ln H_0)=\Big(\frac{\ln10}{2}\Big)^2\Big[\Big(\sum_{\rm A}V_i^{-1}\Big)^{-1}+\Big(\sum_{\rm HF}V_i^{-1}\Big)^{-1}\Big].
\end{equation}
The anchor term cannot fall below
\begin{equation}
\sigma_{\rm A}(\ln H_0)=\frac{\ln10}{2}\,\frac{\sigma_{\rm eff}}{\sqrt{N_{\rm A}}},
\end{equation}
and $N_{\rm A}$ is bounded by the number of Seyfert galaxies within the anchor reach (Fig.~\ref{fig:path5}, right): within 40~Mpc the floor is 8.0\% even if all 27 were detected. For a constant $V_i=\sigma_{\rm eff}^2$, with $\sigma_{\rm eff}=0.36$~dex and the detected numbers of Table~\ref{tab:e2e}, the error budget above, which uses only the detected sources, gives 11\% and 6.5\% for the networks with $f=10$ and 40 and anchors within 100~Mpc, slightly above the mock results, which also use the non-detections: the forecasts are set mainly by the numbers of anchors and distant sources, and are conditional on the coronal ensemble. Two effects do not average down. A difference $\Delta a$ in mean zero point between anchors and distant sources biases the inferred Hubble constant,
\begin{equation}
\frac{H_0^{\rm inf}}{H_0}=10^{\Delta a/2},
\end{equation}
so $\Delta a$ must stay below 0.04~dex for 5\%. And masses that scale with distance, such as dynamical masses, cannot be used, since they weaken the dependence of the predicted luminosity on distance.

\section{Opacity of the Universe to neutrinos}
\label{sec:opacity}
If neutrinos are attenuated by an optical depth $\tau=d/\lambda$, with mean free path $\lambda$, and the intrinsic luminosity calibration is held fixed, the inferred distance and Hubble constant are
\begin{equation}
d^{\rm inf}=d\,e^{\tau/2},\qquad H_0^{\rm inf}(d)=H_0\,e^{-d/2\lambda}\simeq H_0\left(1-\frac{d}{2\lambda}\right).
\end{equation}
With $H_0$ fixed and an energy-independent opacity $\kappa=1/\lambda$ fitted to the mock catalogs, the median 95\% upper limits are about 80~Gpc$^{-1}$ for the 14-year IceCube sample, 10~Gpc$^{-1}$ for a global network with $f=5$ and anchors within 60~Mpc, and 3.2~Gpc$^{-1}$ ($\lambda>310$~Mpc) for a global network with $f=10$ and anchors within 100~Mpc. In the fit, the attenuation is applied to every source, anchors included, so that the bound does not assume transparent anchors. These bounds are for an energy-independent, grey opacity. An energy-dependent attenuation would also change the observed index, and since $b<0$ the resulting change in the predicted luminosity can partly compensate the dimming, so that such processes require their own transport model. The bound assumes that the zero point of the relation does not evolve over the $\sim$1~Gyr lookback time of the sample, since such a drift is degenerate with $d/2\lambda$. Mechanisms that would produce an attenuation include neutrino--dark matter scattering~\cite{Arguelles:2017atb,Cline:2022qld,Ferrer:2023txs}, neutrino decay~\cite{Beacom:2002vi,Bustamante:2016ciw}, and scattering on the cosmic neutrino background~\cite{Murase:2019xqi}; decoherence~\cite{Stuttard:2020qfv} would instead change the flavour composition, not the total flux; scattering of cosmic rays on relic or supernova neutrinos would instead add neutrinos~\cite{CiscarMonsalvatje:2024tvm,Herrera:2024boosted,Herrera:2025snboost}.

\section{Systematic uncertainties}
\label{sec:systematics}
\begin{itemize}
\item \emph{Selection.} Distant detections sample the bright tail of the population. Analysing the whole X-ray parent sample, including non-detections~\cite{Herrera:2026now}, accounts for this, provided that the detection probability of the telescope, which depends on the flux, the spectrum and the declination, is known in every direction. A Hubble flow deeper than $z\simeq0.05$ also requires a non-Gaussian model of the population (Sec.~\ref{sec:e2e}).
\item \emph{Contamination.} Sources whose neutrinos do not originate in the corona, such as jetted AGN or starbursts, and chance associations with unrelated neutrinos would not follow the relation. Selecting radio-quiet Seyfert galaxies limits them, and the rest can be modelled as an outlier population in the likelihood, as for non-Ia supernovae~\cite{Kunz:2006ih}.
\item \emph{Peculiar velocities.} Random velocities of 300~km~s$^{-1}$ are included in the fit, but coherent flows do not average down and must be corrected with a model of the local velocity field~\cite{Carrick:2015xza}, as in supernova cosmology.
\item \emph{Anchors versus distant sources.} Curvature of the relation, or a difference in mean loading or mass calibration between the two samples, shifts the zero point. Anchors spanning the indices and masses of the distant sources limit this effect.
\item \emph{Detector response.} The fitted index of a curved spectrum depends on the response: the same spectrum gives $\gamma=2.9$--3.3 between declinations $+60^\circ$ and $-5^\circ$. We therefore define $\gamma$ through the reference response at $\delta=0$, the declination of NGC 1068: each source is fitted with a common curved template folded through its own response, and $\gamma$ and the band flux are computed from the fitted template with the reference response. This recovery must be tested through different declinations, energy reconstructions and backgrounds before the relation is calibrated.
\item \emph{Gas around the corona.} Hadronuclear neutrinos from escaping protons add scatter and offset obscured sources (Sec.~\ref{sec:pp}).
\item \emph{Model dependence.} The corona model motivates the relation, but the ladder is ultimately calibrated on data.
\end{itemize}

\end{document}